\documentclass{optica-article}

\journal{opticajournal} 

\articletype{Research Article}

\usepackage{lineno}
\usepackage{float}
\usepackage{soul}

\begin{document}

\title{Widely Tunable Slow/Fast Light in a Twisted Gain Medium}

\author{YouQian Li,\authormark{1,*}, Neel Choksi, \authormark{1} Li Qian \authormark{1}}

\address{\authormark{1}Department of Electrical and Computer Engineering, University of Toronto, Toronto, Ontario, Canada}

\email{\authormark{*}youqian.li@mail.utoronto.ca} 


\begin{abstract*} 
Polarization-dependent gain in twisted birefringent media has recently been shown to produce ultra-narrow spectral features. Here, we experimentally demonstrate polarization-controlled slow and fast light exploiting this mechanism in a spun birefringent fiber (SBF). By simply varying the signal polarization, the gain response can be tuned between a narrow dip yielding fast light and a conventional broad peak yielding slow light.  Relative group delays from $-132$ ns to $+130$ ns are measured in the optical domain, corresponding to an unprecedented total tunable range of $262$ ns in fiber. Although stimulated Brillouin scattering (SBS) is employed here due to its inherent wavelength tunability, the approach is fully compatible with other polarization-dependent gain mechanisms. These results establish twisted birefringent media as a versatile, resonator-free platform for a broad range of slow and fast light tuning, unlocking new opportunities for tunable optical delay lines and narrow-band, high-precision sensing.
\end{abstract*}

\section{Introduction}

Slow and fast light phenomena enable the control of the group velocity of an optical signal through engineered dispersion. These effects have been extensively investigated in systems such as electromagnetically induced transparency \cite{boller1991,Hau1999,Wheeler2010}, Bragg gratings \cite{Vigneron2020,Skolianos2016,Vanko2024,Dwivedi2019,Chen2024}, photonic crystals \cite{an2017,jain2016}, microresonators \cite{Jing2015,Kim2015}, and optical fibers \cite{Thevenaz2008,Khurgin2010,Boyd2009,Okawachi2005}. Their applications span tunable optical delay lines, microwave photonics, and enhanced interferometric sensing \cite{Tucker2005,Shi2007OL,Shi2007PRL,Shahriar2007}. Many of these applications demand large group delays, broad tunability, low signal loss, and seamless compatibility with fiber-optic infrastructures. 

Although large group delays can be achieved via strong dispersion near narrow spectral features, in solid-state systems, such features are typically achieved using high quality-factor (high-$Q$) optical resonators \cite{Jing2015,Kim2015}, which introduce significant coupling losses when interfaced with optical fibers. All-fiber, low-loss approaches are therefore highly desirable. 

Here, we experimentally demonstrate widely tunable slow and fast light with signal gain directly within an optical fiber. Our approach builds on the ultra-narrow spectral gain dip first observed by Choksi \emph{et al.}, which arises from the interplay between polarization-dependent gain and frequency-dependent polarization eigenmodes in twist media (specifically, a spun birefringent fiber, or SBF)  \cite{Choksi2022}. It is a resonator-free approach that provides a largely tunable group delay with signal gain, while preserving the advantages of an all-fiber platform. 

Although we utilize stimulated Brillouin scattering (SBS) as the polarization-dependent gain mechanism, our approach is fundamentally distinct from previous SBS-based slow and fast light demonstrations\cite{Okawachi2005,Song2008,Gan2014,Shumakher2006,Zadok2011PolarizationSBS}. The narrow spectral feature produced by polarization-dependent gain in a twisted medium is more than an order of magnitude narrower than the conventional SBS gain in the fiber. Furthermore, SBS is not fundamental to our approach; any other polarization-dependent gain mechanism in twisted birefringent media, such as Raman scattering and four-wave
mixing 
\cite{Choksi2024TurningFWMOnOff,Choksi2024VectorTheoryNonlinearities}, can also produce the narrow feature and the associated slow and fast light. 

By exploiting the ultra-narrow Brillouin gain dip, group-delay tuning is achieved solely through signal polarization control. When the signal and pump polarizations are aligned to nearly orthogonal eigenmodes, a sharp dip emerges in the gain spectrum, causing the signal to experience group advancement (fast light). Conversely, When the signal polarization is adjusted to be parallel to the pump, a conventional gain peak is obtained, resulting in group delay. Through this polarization control mechanism, we measure group delays ranging from $-132$ ns (fast light) to $+130$ ns (slow light). To the best of our knowledge, this is by far the largest demonstrated group delay tuning range at optical frequencies obtained in a fiber.

\section{Group Delay from Brillouin Gain Spectrum}

The ultra-narrow spectral dip in the Brillouin gain spectrum produces a strong dispersive response through the Kramers-Kronig relation. For a measured Brillouin gain $G(\omega)=\frac{I(L)}{I(0)}$ over the fiber length $L$, an effective gain coefficient can be defined as
\begin{equation}
g(\omega)=\frac{\ln G(\omega)}{L}.
\label{eq:1}
\end{equation}
This gain coefficient is related to the imaginary part of the refractive index, $\kappa(\omega)$, via
\begin{equation}
\kappa(\omega)=-\frac{g(\omega)c}{2\omega},
\label{eq:2}
\end{equation}
where $c$ is the speed of light in vacuum. The real part of the refractive index is then obtained from the Kramers-Kronig relation
\begin{equation}
n(\omega)=1+\frac{2}{\pi}P\int_0^\infty \frac{\omega'\kappa(\omega')}{\omega'^2-\omega^2}d\omega',
\label{eq:3}
\end{equation}
where $P$ denotes the Cauchy principal value of the integral \cite{Choksi2022,Boyd2019}. The accumulated phase and the corresponding group delay are then
\begin{equation}
\phi(\omega)=-\frac{\omega n(\omega)L}{c},
\qquad
\tau(\omega)=-\frac{d\phi}{d\omega}.
\label{eq:4}
\end{equation}
These relations directly connect the measured SBS gain spectrum to the expected group delay response; a dip in the gain spectrum would produce fast light (group advancement), whereas a gain peak would produce slow light (group delay) \cite{Boyd2009}.

\label{section:2}

It is worth noting that the calculation of the expected group delay using the conventional Kramers–Kronig relation in (\ref{eq:3}) assumes that the measured gain spectrum represents the imaginary part of a linear, causal susceptibility \cite{Hutchings1992}. This assumption is generally valid in the small-signal regime, where the pump can be considered undepleted. When pump depletion is significant, the Kramers-Kronig relation expressed in (\ref{eq:3}) no longer holds. Though generalized Kramers-Kronig relations can be formulated for nonlinear susceptibilities, these relations generally involve additional assumptions regarding the nonlinear perturbation and its frequency dependence \cite{Hutchings1992}.

\section{Experimental Setup and Measurement Method}
\begin{figure*}[htbp]
\centering\includegraphics[width=1\linewidth]{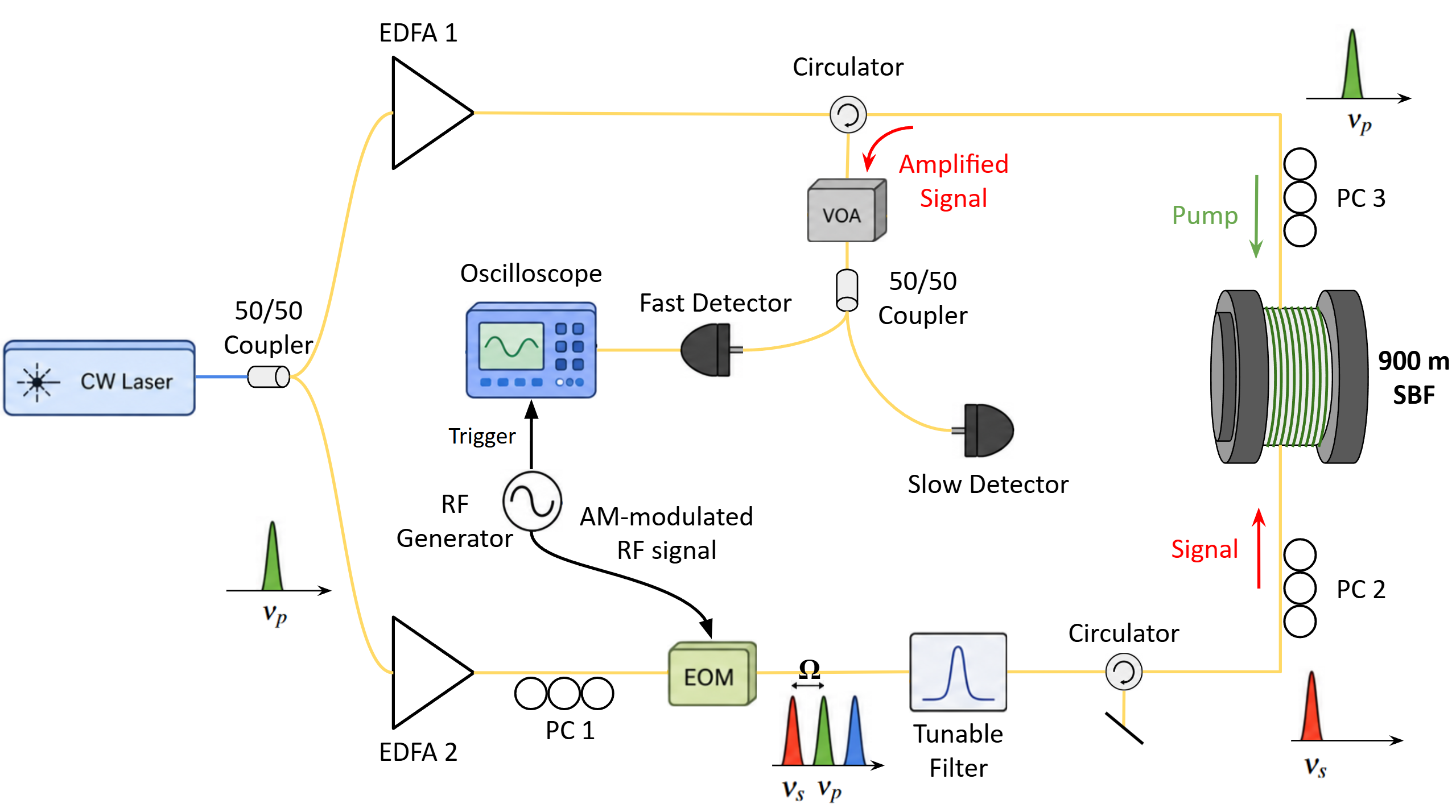}
\caption{Experimental set up for slow/fast light measurement; The blue, yellow, and black line connections represent polarization-maintaining fiber (PMF), single-mode fiber (SMF), and electrical coaxial cable, respectively. EDFA: Erbium-doped fiber amplifier; PC: Polarization controller; EOM: Electro-optical amplitude modulator; VOA: variable optical attenuator; SBF: Spun birefringent fiber; $\Omega$: CW frequency of RF signal; $\nu_p$: pump frequency; $\nu_s$: signal frequency.}
\label{fig:setup}
\end{figure*}

The experimental setup is shown schematically in Fig. \ref{fig:setup}. Both the pump and signal are derived from the same continuous-wave laser source at a wavelength of 1554.616 nm. Their optical powers are independently controlled using erbium-doped fiber amplifiers (EDFAs) 1 and 2, while their polarizations at the input of the SBF are independently adjusted using PC 3 and PC 2, respectively. The signal is frequency downshifted from the pump by selecting the first lower-frequency sideband generated by an electro-optic amplitude modulator (EOM). The signal-pump frequency detuning, $\Omega$, is therefore directly controlled by the RF frequency applied to the EOM.

\begin{figure}[htbp]
\centering\includegraphics[width=1\linewidth]{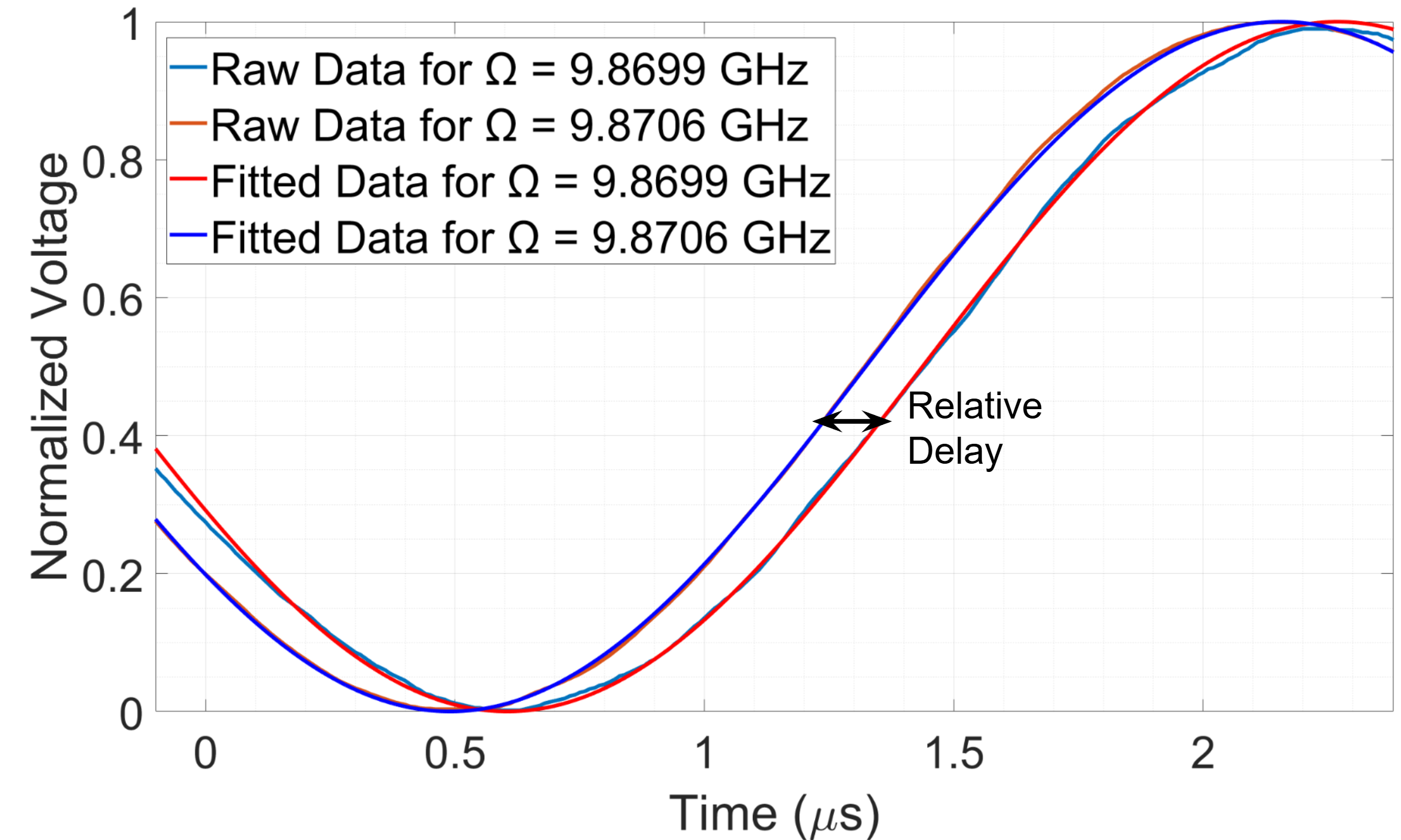}
\caption{Raw signal waveforms and the corresponding fitted cosine curves for $\Omega$ = 9.8699 GHz and $\Omega$ = 9.8706 GHz; the relative group delay between these two downshift frequencies is represented by the black arrow.}
\label{fig:wavecompare}
\end{figure}

For group delay measurements, the RF driving signal sent to the EOM is sinusoidally modulated in amplitude, resulting in a sinusoidally amplitude-modulated (AM) optical signal. Following SBS amplification, the signal waveform is detected using a fast photodetector and displayed on an oscilloscope. The relative group delay is determined by fitting the detected intensity waveform to a cosine function and measuring its temporal shift relative to a reference waveform, as illustrated in Fig. \ref{fig:wavecompare}.

Several experimental parameters were optimized to minimize waveform distortion while maintaining a sufficient signal-to-noise ratio (SNR). The EOM was biased at approximately three-quarters of the voltage interval between the quadrature point and $V_\pi$, providing approximately linear amplitude modulation while suppressing the base-band carrier. A modulation depth of 40$\%$ was selected as a compromise between the increased waveform distortion associated with larger modulation depths and the reduced SNR associated with smaller modulation depths. The modulation frequency was set to 300 kHz, providing sufficiently low time jitter while keeping the separation of the AM generated sidebands small relative to the linewidth of the SBS spectral dip. The effective load resistance for the fast photodetector was set to 9.9 k$\Omega$, providing a compromise between the waveform distortion associated with increased rise time at higher load resistances and the reduced voltage SNR at lower load resistances.

Measurement artifacts associated with photodetector nonlinearity and pump backscattering were also accounted for. The optical power input to the photodetector was attenuated using a variable optical attenuator (VOA) to maintain operation within the linear response regime while preserving sufficient SNR for accurate waveform fitting. Pump Rayleigh backscattering in the signal detection path was characterized by measuring the detected power in the absence of the signal and was accounted for when determining the SBS gain. 

The narrow spectral dip is highly sensitive to polarization and environmental perturbations. Airflow, temperature fluctuations, and mechanical vibrations can modify the position and shape of the spectral dip through polarization drifts. To improve stability, passive polarization-stabilization methods were employed: most fiber components were enclosed within a Plexiglas chamber; exposed fiber sections were secured to minimize mechanical vibrations; and the 900-m SBF coil was immersed in distilled water to provide thermal insulation.

The stability of the spectral dip was monitored throughout the measurement process by repeatedly sweeping the RF frequency across the Brillouin bandwidth while recording the corresponding gain spectrum on the oscilloscope. A semi-automated acquisition procedure was implemented to reduce the total measurement time. At each selected RF frequency $\Omega$, the SBS gain spectrum was first recorded in sweep mode. The signal generator was then switched to CW mode, amplitude modulation was enabled, and the temporal waveform was acquired. Immediately following waveform acquisition, the gain spectrum was recorded again. The change in the spectral dip position between the two gain spectra was used to quantify the drift that occurred during the waveform measurement. Measurements were accepted only when the dip position drift was less than 1 MHz. For accepted measurements, the dip position during waveform acquisition was taken as the average of the dip positions measured immediately before and after the acquisition. This approach assumes a linear drift in dip position over the measurement interval, which was verified by monitoring the gain spectrum in real-time.

The horizontal uncertainty in the RF frequency detuning, $\Omega-\Omega_B$ (where $\Omega_B$ is the Brillouin frequency of the SBF), was determined from the measured spectral dip drift during each acquisition. The uncertainty in the measured group delay was estimated from repeated measurements performed far from the spectral dip, where the relative group delay is expected to remain approximately constant. These measurements yielded a standard deviation of 11 ns.

\section{Results}
\subsection{Gain dip and fast light response}
\begin{figure}[H]
\centering\includegraphics[width=0.7\linewidth]{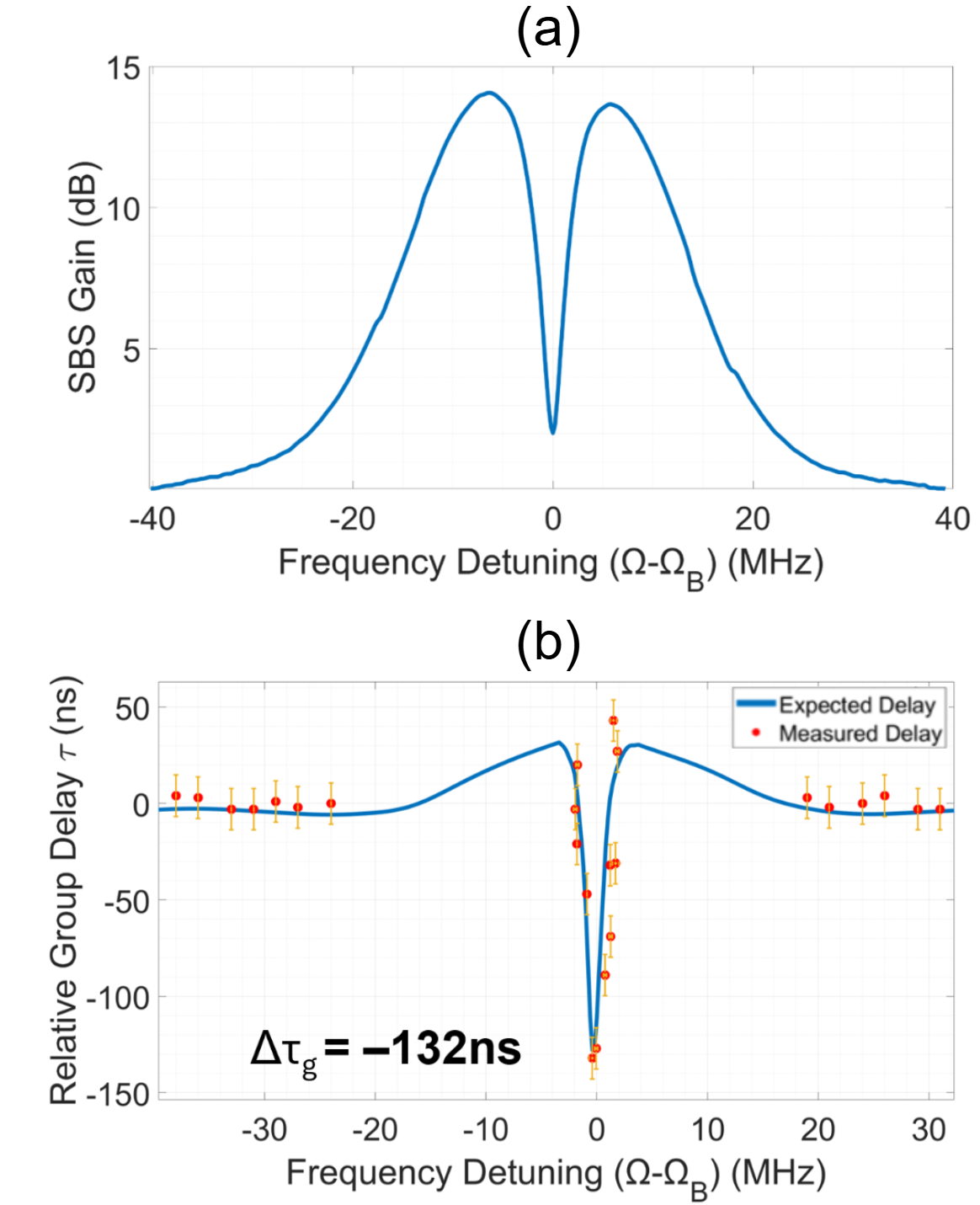}
\caption{(a) Measured Brillouin gain spectrum when signal and pump are nearly orthogonal polarization eigenmodes, showing the dip. (b) Solid line shows the expected group delays, calculated from (a) using Eqs. (\ref{eq:1})-(\ref{eq:3}), and symbols with error bars indicate measured data points, showing a relative delay of $-$132 ns near the spectral dip} frequency.
\label{fig:fast}
\end{figure}

Figure \ref{fig:fast}(a) shows the measured Brillouin gain spectrum with the narrow spectral dip when the signal and pump polarizations are nearly orthogonal eigenmodes. The signal and pump powers before entering the SBF are $-15.3$ dBm and 15.7 dBm, respectively. Experimentally, the measured relative group delay reaches -132 ns (i.e., group \textit{advancement}) near the spectral dip center, as shown in Fig. \ref{fig:fast}(b). The total relative delay change across the dip is therefore approximately 175 ns. The expected delay is calculated from the measured spectrum using Eqs. (\ref{eq:1})-(\ref{eq:4}). In general, the measured delay follows the expected trend from the Kramers-Kronig calculation.

The settings used in the experiment create a dip that has a 3-dB linewidth of approximately 6 MHz, which is significantly broader than the ultra-narrow dip previously observed under higher pump power conditions \cite{Choksi2022}. This broader linewidth reduces the achievable fast light group delay but improves stability during data collection. Additional stabilization systems, such as active polarization feedback, must be used to conduct measurements with narrower dips to achieve even higher relative group delays.  

\subsection{Polarization controlled transition from fast to slow light}
\begin{figure}[htbp]
\centering\includegraphics[width=0.7\linewidth]{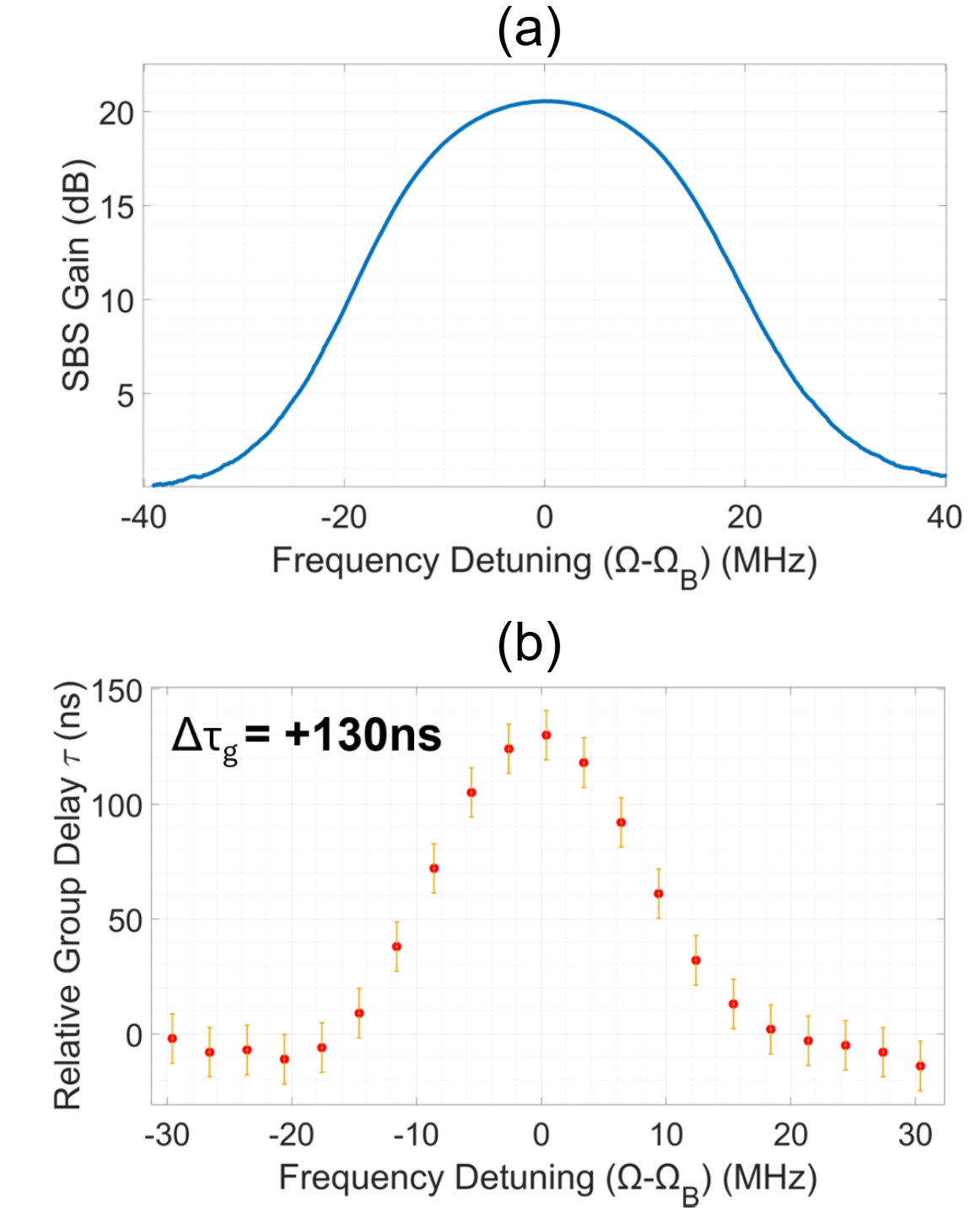}
\caption{(a) Measured Brillouin gain spectrum when signal and pump are nearly parallel polarization eigenmodes, showing ordinary SBS resonance without dip. (b) The measured results showing a relative group delay of $+$130 ns near the Brillouin frequency.}
\label{fig:slow}
\end{figure}

The spectral dip, indeed, the entire SBS gain spectrum, can be altered by changing the signal polarization while keeping the pump condition fixed. When the signal polarization is adjusted to the eigenmode that is nearly parallel to the pump polarization, the gain dip disappears, and the Brillouin gain spectrum becomes a conventional gain peak without the dip, as shown in Fig. \ref{fig:slow}(a). 

In this case, the measured delay reaches $+$130 ns near the Brillouin frequency, as shown in Fig. \ref{fig:slow}(b). Here, the expected group delays are not calculated for the following reason. The co-polarized SBS spectrum exhibits significant pump depletion and gain saturation, producing a rounded gain profile, as shown in Fig. \ref{fig:slow}(a). As discussed in Section \ref{section:2}, conventional Kramers-Kronig model does not apply here, and a generalized Kramers-Kronig model involving higher-order nonlinear susceptibilities and additional assumptions is required to predict the expected delay in this case, which is beyond the scope of this work.

Combining the fast and slow light cases, we show that adjusting the signal polarization alone tunes the system from fast light associated with the dip to slow light associated with the ordinary SBS gain resonance. The measured group delay is tunable from $-$132 ns to $+$130 ns, corresponding to a total tuning range of 262 ns. The result demonstrates that the polarization dependent gain of SBS using SBF provides an additional degree of freedom for slow/fast light control beyond the pump power and pump wavelength tuning commonly used in standard SBS systems.

\section{Discussion}
The demonstrated polarization controlled group delay is distinct from conventional SBS slow light in standard fiber. In standard fiber SBS, the dominant control parameters are pump wavelength, pump power, and pump spectral shape \cite{Thevenaz2008}. In the SBF system, the frequency dependent polarization eigenmodes create a sharp spectral dip whose location and shape depend strongly on signal polarization. This allows the same fiber platform to produce both fast light and slow light through polarization control.

The measured delay range of 262 ns is larger than that of fiber-based slow/fast light demonstrations using fiber Bragg gratings and SBS in conventional fibers. If we compare the delay we achieved with the differential group delay of a typical polarization-maintaining (PM) fiber of comparable length \cite{Lu2020GroupBirefringenceDispersion}, ours is about two orders of magnitude larger. Our tunable delay range is of the same order of magnitude of that achieved in \cite{Shakthi2020AnalogueEIA}, but the latter was achieved in the RF domain, using RF signals produced by the interference of orthogonal SBS signals at the photodetector. In contrast, our delay is achieved directly in the optical domain.

Furthermore, the delay is generated by a resonator-free, gain based fiber system. The absence of a resonator avoids the need for high-Q cavity fabrication, while the SBS process provides wide wavelength tunability through the pump wavelength. The additional polarization degree of freedom may be useful for applications such as interferometric sensors, where a large group index variation over a narrow bandwidth is desirable.

Lastly, we note that this method, like all other slow/fast light demonstrations based on sharp spectral features, is limited by the fundamental delay-bandwidth trade-off. Therefore, the present method does not offer any advantage in the delay-bandwidth product, making its implementation more suitable for narrow-band signals or sensing applications rather than broadband optical buffering in communication networks. Future work should focus on active stabilization, higher pump power operation, and characterization of the delay-bandwidth product as a function of dip linewidth, pump power, and signal polarization.

\section{Conclusion}
We have experimentally demonstrated slow and fast light based on polarization-dependent gain in a twisted birefringent medium. Using the ultra-narrow Brillouin gain dip in SBF, we achieved a total group delay range of 262 ns. The demonstrated control is achieved solely through polarization tuning and spans both fast and slow light regimes. These results establish polarization-dependent gain in twisted birefringent media as a new approach to resonator-free slow/fast light control. Since the underlying mechanism is not limited to SBS, other polarization-dependent gain processes may provide alternative implementations, opening opportunities for tunable optical delay, nonlinear optical processing, and narrow-band, high precision sensing.

\section*{Funding}
We acknowledge funding from Canada Research Chair program (CRC-2022-00233), Canada Foundation for Innovation and Ontario Research Fund (CFI-IF-33415 and CFI-IF-43072), and NSERC Discovery Grant (RGPIN-2026-06780).

\section*{Disclosures}
The authors declare no conflicts of interest.

\section*{Data availability}
Data underlying the results presented in this paper are not publicly available at this time but may be obtained from the corresponding author upon reasonable request.


\newpage
\bibliography{youqian}
\end{document}